\documentclass[11pt]{article}
\usepackage[a4paper,margin=2.2cm]{geometry}
\usepackage{amsmath,amssymb,bm,mathtools}
\usepackage{graphicx}
\usepackage{booktabs}
\usepackage{microtype}
\usepackage{physics}
\usepackage[
  bookmarks=true,
  colorlinks,
  linkcolor=blue,
  urlcolor=blue,
  citecolor=blue,
  plainpages=false,
  pdfpagelabels,
  final,
  breaklinks=true
]{hyperref}
\usepackage{authblk}
\usepackage{enumitem}
\newcommand{\Pcal}{\mathcal{P}}

\newcommand{\Cx}{\hat C_\chi}

\title{Hidden Chirality of Quantum Light}
\author[1,2]{Philipp Stammer\thanks{Email: \href{mailto:philipp.stammer@icfo.eu}{philipp.stammer@icfo.eu}}}
\affil[1]{ICFO -- Institut de Ciències Fotòniques, 08860 Castelldefels (Barcelona), Spain}
\affil[2]{Atominstitut, Technische Universität Wien, 1020 Vienna, Austria}
\date{}

\begin{document}
\maketitle

\begin{abstract}

We introduce a form of bright quantum light possessing handedness without helicity. Such light fields carry a hidden symmetry degree of freedom, where chirality is exclusively encoded in the correlations between field fluctuations. We achieve this by making chirality a property of the quantum state itself, which separates it from the conventional theory of synthetic chiral light and imprints the handedness directly in correlations that exceed classical bounds, rather than in the classical electromagnetic waveform. Remarkably, such a field is achiral in its mean field, first-order polarization and photon helicity while a quantum optical pair-chirality pseudoscalar witnesses its hidden handedness. For a canonical set of states we show that the underlying mechanism is a reference-free coherence between mirror-related quantum optical processes. These results establish the new property of hidden quantum chirality of light, carried by field correlations, and provide a route to encode information in the symmetry structure of continuous variable states.

\end{abstract}

\section*{Hidden Quantum Chirality of Light}

Chirality distinguishes an object from its mirror image. For light, this distinction has traditionally been assigned to a classical electromagnetic field. Circular polarization carries helicity, synthetic chiral fields trace three-dimensional electric-field trajectories, and structured beams can distribute handedness in space and endow it with topology~\cite{tang2010optical, bliokh2011characterizing, coles2012chirality, ayuso2019synthetic, neufeld2022unambiguous, mayer2024chiral}. These ideas have turned the optical field geometry into a powerful control parameter for spectroscopy~\cite{tang2010optical, ayuso2022ultrafast, tang2011enhanced, cireasa2015probing, ordonez2018generalized, beaulieu2018photoexcitation} and nonlinear optics~\cite{neufeld2018optical, heinrich2021chiral, ayuso2021enantio}, including enantiosensitive harmonic generation~\cite{neufeld2019ultrasensitive, ayuso2021enantio}. In each case, however, the handed object can be identified with a deterministic field configuration or with an imbalance between opposite helicities.
In parallel progression, the rapid development of bright squeezed light provides a way to control multiphoton processes through field fluctuations~\cite{stammer2025colloquium, rasputnyi2024high, spasibko2017multiphoton, rivera2025structured}. Recent studies have explored the role of quantum fluctuations in electron emission and atomic tunneling~\cite{heimerl2025quantum, jiang2026nonlinear}, and their influence on high-harmonic generation~\cite{stammer2026fluctuation, rivera2026attosecond} or attosecond measurements can in turn probe the quantum properties of light~\cite{stammer2026attosecond, stammer2026entanglement}. Furthermore, in polarization optics, higher-order correlations can reveal polarization structures invisible to first-order measurements~\cite{klyshko1992multiphoton,de2014unpolarized, forbes2022optical}, and experiments on macroscopic Bell states provide a setting in which such correlations can be studied across two colors~\cite{iskhakov2011macroscopic, iskhakov2012polarization, kanseri2013multiphoton, iskhakov2011polarization}.

This progress in shaping the fluctuations of quantum light raises a fundamental question beyond the interest in modifying the optical response of matter, namely, if an electromagnetic field can still possess handedness even if its classical waveform or polarization property is achiral. This work therefore answers the question of \emph{whether handedness itself can reside entirely in the correlations of the quantum state of light?} 

We show that this hidden handedness is carried by the relative phase of two quantum optical mirror-processes. It leaves the mean field, the polarization of each color and the photon helicity featureless, survives complete randomization of the absolute optical phase, and exceeds the bound obeyed by all classical fields. This leads to the notion of \emph{hidden quantum chirality of light}.

\section*{Chirality of Quantum States}

A chiral object cannot be made identical to its mirror image by any allowed proper transformation. To introduce the concept of \textit{quantum chirality of light}, we consider a collinear beam propagating along $+z$. The proper transformations that preserve this direction form the group $G_+$~\cite{collins2005quantum}, which consists of rotations around $z$ and translations in time and along $z$. Let $\mathcal{P}$ be the mirror transformation in a plane containing the propagation axis, and $U_g$ are the unitary transformations corresponding to the group $G_+$. We call a state $\rho$ \emph{chiral} if
\begin{equation}
    \rho \neq U_g \, \mathcal{P} \rho \, \mathcal{P}^\dagger U_g^\dagger \quad \text{for all } g \in G_+ .
\label{eq:def}
\end{equation}

Given the mirror transformation $\Pcal$, the state $\rho_M= \Pcal \rho \Pcal^\dagger$ is the mirror state of $\rho$, such that acting with the unitary $U_g$ aims to rotate the mirror state $U_g \rho_M U_g^\dagger$ onto the original state $\rho$. If these two states are not equal, there is handedness within the quantum state $\rho$~\cite{heger2025tracking}, which defines the \emph{chirality of quantum states}. 
In the following we uncover that the encoded quantum correlations can carry chirality albeit the classical field and the helicity imbalance are achiral, which manifests the new concept of quantum chirality.

Furthermore, we call chirality \emph{hidden} when a light field is superimposable on its mirror image at the level of its mean field $d_i=\expval*{\hat a_i}$ and one-photon coherences $N_{ij}=\expval*{\hat a_i^\dagger\hat a_j}$, yet its full quantum state $\rho$ is chiral. In this case, a single proper transformation simultaneously superimposes the mean electromagnetic waveform, spectrum, first-order polarization and helicity on their mirror images, while the handedness resides in correlations beyond this level of description. When the same transformation also superimposes the anomalous moments $M_{ij}=\expval*{\hat a_i\hat a_j}$, chirality remains hidden even from the complete covariance matrix. We further certify this hidden chirality as \emph{quantum} when the correlations carrying the handedness cannot be reproduced by any statistical mixture of classical and achiral states, where classical states are defined as mixtures of coherent states admitting a non-negative Glauber--Sudarshan distribution~\cite{glauber1963coherent,sudarshan1963equivalence}.

\section*{Quantum optical pair-chirality pseudoscalar}

To identify and detect hidden chirality of quantum states, consider two quantum optical mirror processes, described by operators $\hat A$ and $\hat B$, that are mirror reflections of each other, $\mathcal{P} \hat A \mathcal{P}^\dagger = \hat B$ and $\mathcal{P} \hat B \mathcal{P}^\dagger = \hat A$, with $[\hat A,\hat B] = [\hat A,\hat B^\dagger] = 0$. The closed coherence between the two processes $\Gamma_\chi =\expval*{\hat B^\dagger \hat A}$ removes the common phase, and even in the case of equal pair number moments of the two processes $\expval*{\hat A^\dagger \hat A}$ and $\expval*{\hat B^\dagger \hat B}$, the relative coherence $\Gamma_\chi$ can be nontrivial. Since mirror reflection exchanges the two processes it maps $\Gamma_\chi \to \Gamma_\chi^*$. Its imaginary part is therefore a signed handedness that is invariant under proper alignment and odd under mirror reflection, $\mathrm{Im} (\Gamma_\chi) = \expval*{\Cx}$, with the Hermitian pair-chirality operator
\begin{equation}
    \Cx = \frac{\hat A \hat B^\dagger - \hat A^\dagger \hat B}{2i}.
\label{eq:C}
\end{equation}

If $\hat A$ and $\hat B$ transform identically under the group of proper transformations $G_+$ of spatio-temporal transformations (Appendix), then
\begin{equation}
    U_g^\dagger \Cx U_g = \Cx \quad (g \in G_+), \qquad \Pcal \Cx \Pcal^\dagger = -\Cx .
\label{eq:sym}
\end{equation}

Using the introduced notion of chirality of quantum states from before, and the definition of the pair-chirality pseudoscalar, we obtain the first key result by providing a witness for hidden chirality. 
Suppose the state $\rho$ is superimposable on its mirror image $\rho = U_g \mathcal{P} \rho \Pcal^\dagger U_g^\dagger$ for some $g \in G_+$, and using the cyclic property of the trace together with Eq.~\eqref{eq:sym}, we obtain $\expval*{\Cx} = -\expval*{\Cx}$. Hence, for a state that can be rotated to its mirror we have $\expval*{\Cx} =0$. This leads to the following theorem, which is proven in the Appendix, to witness hidden chirality.\\

\emph{Theorem 1. (Hidden chirality witness)}
For any optical quantum state $\rho$, a nonzero expectation value of the pair-chirality pseudoscalar provides a sufficient condition for chirality,
\begin{equation}
    \expval*{\Cx}_\rho \neq 0 \quad\Longrightarrow\quad \rho \neq U_g \Pcal\rho \Pcal^\dagger U_g^\dagger \qquad \forall\,g\in G_+.
    \label{eq:witness}
\end{equation}

Hence, $\rho$ is chiral. If the mean field $d$ and the one-photon coherence matrix $N$ are simultaneously superimposable on their mirror images, the witnessed chirality is furthermore hidden from first-order optical measurements. \\

Theorem~1 applies to arbitrary optical quantum states $\rho$, including Gaussian and non-Gaussian states. The criterion is sufficient but not necessary, since hidden chirality can also reside in higher-order field coherences. Moreover, classical stochastic fields can exhibit mirror-asymmetric correlations, such that an additional criterion is required to establish the quantum character of the observed handedness.

\begin{figure}[t]
    \centering
    \includegraphics[width=0.49\columnwidth]{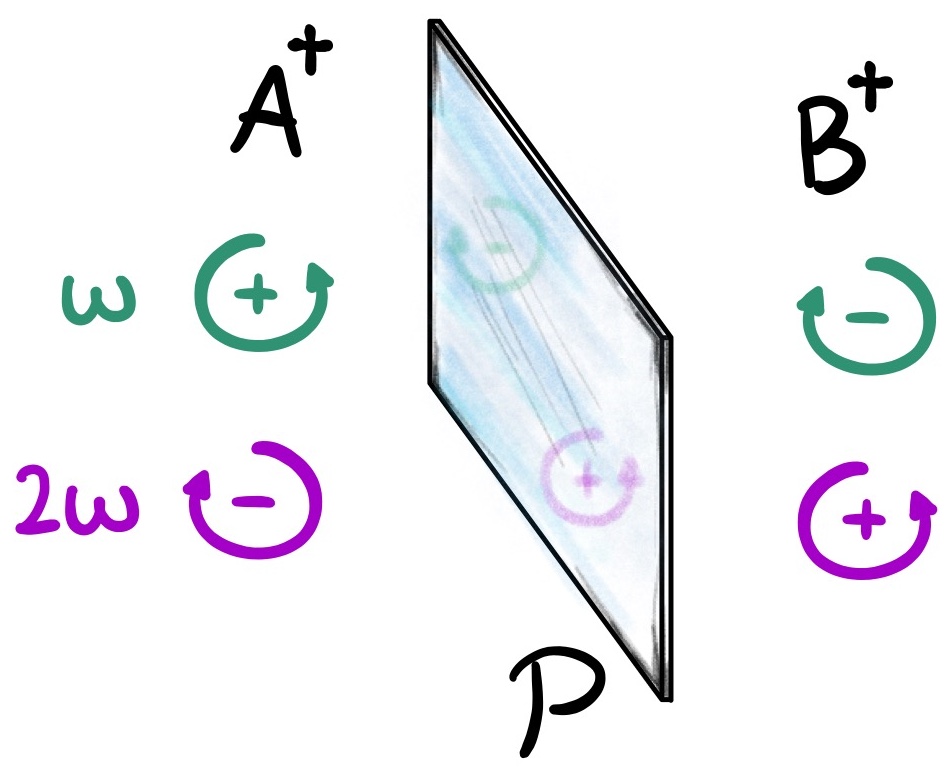}
    \caption{\textbf{Hidden quantum chirality of light.} Two mirror-related quantum optical processes, $\hat A^\dagger$ and $\hat B^\dagger$, each create a photon pair of opposite helicities (in the circular polarization basis $\pm$) at frequencies $\omega$ (green) and $2\omega$ (purple). Mirror reflection $\Pcal$ reverses the helicity of each photon and exchanges the two processes, both of which carry zero total helicity. }
\label{fig:cartoon}
\end{figure}

\section*{Canonical family of bright quantum enantiomers}

To understand the hidden chirality, we introduce a canonical family of bright quantum enantiomers. Therefore, consider the collinear two-color field with frequencies $\omega$ and $2\omega$ in the circular polarization basis $(\hat a_1, \hat a_2, \hat a_3, \hat a_4) = (\hat a_{\omega,+} , \hat a_{\omega,-}, \hat a_{2\omega,+}, \hat a_{2\omega,-})$. Under the mirror operation in the plane containing the propagation direction exchanges $1 \leftrightarrow 2$ and $3 \leftrightarrow 4$ such that we have $\Pcal \hat a_1 \Pcal^\dagger = \hat a_2$ and $\Pcal \hat a_3 \Pcal^\dagger = \hat a_4$. The mirror-related pair processes are $\hat A = \hat a_1 \hat a_4$ and $\hat B = \hat a_2 \hat a_3$, where each involve one photon of either helicity and frequency with the processes being degenerate with the same total energy of $3 \hbar \omega$. Hence, the mirror-processes are unchanged by rotations and acquire the same phase under temporal translation. 

Squeezed vacuum states generated by coherent superpositions of polarization-resolved pair-creation processes are well established in the study of multiphoton entanglement and macroscopic Bell states~\cite{durkin2002multiphoton, iskhakov2011macroscopic, iskhakov2012polarization, kanseri2013multiphoton}. Here we investigate the handedness associated with the relative phase between two such mirror-related processes.
The canonical family of bright quantum enantiomers is the pair-creation process corresponding to squeezing $\hat S_X(\xi) = \operatorname{exp} (\xi^*\hat X- \xi \hat X^\dagger)$ of equal squeezing strength $r > 0$ and photon number $n =  \sinh^2(r)$ for $\hat X = \hat A, \hat B$. The corresponding state is accordingly given by 
\begin{align}
    \ket{\Psi(\theta, \delta) } = \hat S_{A}(re^{i \theta_{A}}) \hat S_{B}(re^{i \theta_{B}}) \ket{0} .
\end{align}

The squeezing phase of the two processes $\hat A$ and $\hat B$ are respectively given by $\theta_{A} = \theta + \delta /2$ and $\theta_{B} = \theta - \delta /2$. The canonical family parametrically depends on the relative phase $\delta$, whereas $\theta$ is the absolute squeezing phase. 
In the following we will show that the state $\ket{\Psi(\theta, \delta)}$ carries hidden chirality, while being achiral from the classical perspective. 
The only independent nonzero anomalous moments are $M_{14} = \expval*{\hat a_1 \hat a_4} = -\sqrt{n(n+1)}\,e^{i\theta_A}$ and $M_{23}=\expval*{\hat a_2 \hat a_3} = -\sqrt{n(n+1)}\,e^{i\theta_B}$, where each moment connects amplitudes separated by one photon pair and the phase depends on the optical reference. Transferring a photon pair from one mirror processes to the other instead probes their relative phase.

While the chirality witness from Theorem 1 was sufficient to detect hidden chirality, we shall now provide a necessary condition.
This results in the central theorem for the canonical family of quantum chiral light. 
Given the new pair-chirality pseudo-scalar, we find that the expectation value of the pair-chirality witness operator is given by
\begin{equation}
\label{eq:Cvalue}
    \expval*{ \hat C_\chi } = n (n+1) \sin (\delta),
\end{equation}
which implies the necessary and sufficient condition for the state $\ket{\Psi(\delta)}$ to be chiral with the proofs in the Appendix.\\

\emph{Theorem 2. (Hidden chirality of the canonical family)}
For $r>0$ and arbitrary squeezing phase $\theta$,
\begin{align}
    \ket{\Psi (\theta, \delta)} \text{ is chiral} \iff \sin(\delta) \neq 0.
\end{align}

Whenever the state is chiral, its handedness is hidden from first-order optical measurements because $d=0$ and $N=n\mathbf 1$. For $\delta=0$ modulo $2\pi$, the state is mirror invariant, since for $\delta=\pi$ modulo $2\pi$, a time translation by $\pi/(3\omega)$ superimposes the mirror state on the original. The phases $\delta=\pm\pi/2$ give opposite extrema of the signed correlation at fixed photon number $n$, and are the right-handed ($\ket{\Psi_R} = \ket{\Psi(\theta, \delta  = \pi/2)}$) and left-handed ($\ket{\Psi_L} = \ket{\Psi(\theta, \delta  = -\pi/2)}$) quantum enantiomers. 
Hence, the pair-chirality witness is a \emph{complete criterion for hidden quantum chirality}.

\begin{figure}[t]
    \centering
    \includegraphics[width=0.7\columnwidth]{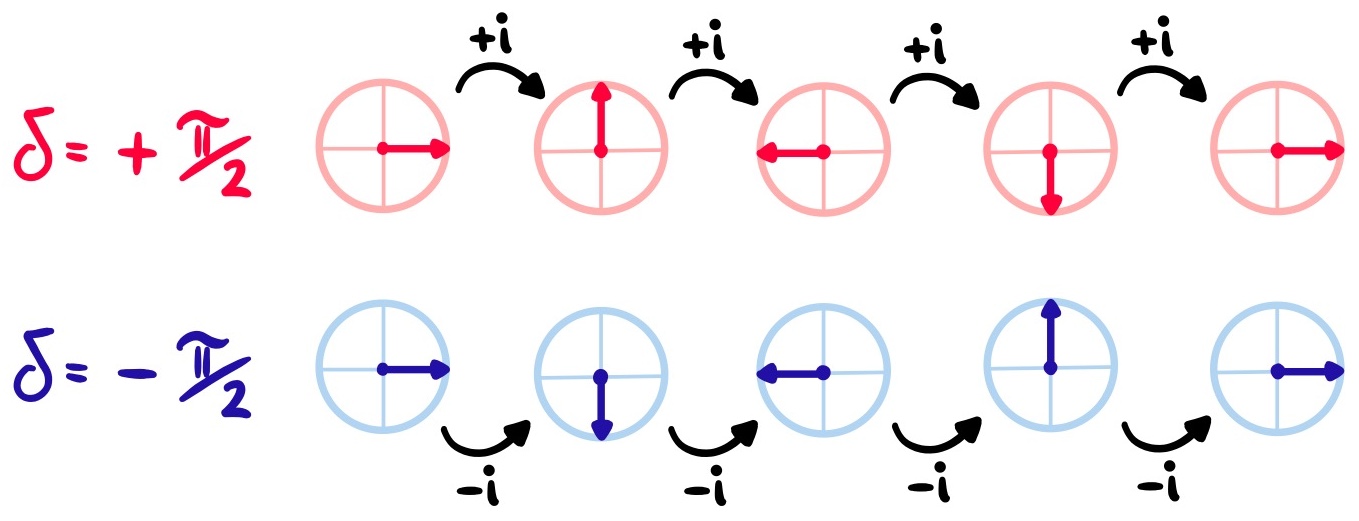}
    \caption{\textbf{Hidden handedness in photon-pair coherences.} The two quantum enantiomers with relative squeezing phases $\delta=+\pi/2$ (red) and $\delta=-\pi/2$ (blue) are illustrated within a sector of fixed total photon-pair number $m=4$. From left to right, the five configurations correspond to the different distributions of photon pairs between the two mirror-related processes $\hat A$ and $\hat B$, with $k=0,\ldots,4$ pairs in $\hat A$ and $m-k$ pairs in $\hat B$. The colored arrows represent the complex probability amplitudes $e^{ik\delta}/\sqrt{m+1}$ of the corresponding Fock state expansion (Appendix). Although all configurations are equally probable for both enantiomers, successive amplitudes differ by a phase factor of $+i$ or $-i$, giving rise to opposite senses of phase progression and therefore reveal hidden handedness. 
    The coherence between different pair allocations within each sector survives complete randomization of the common squeezing phase, preserving the hidden handedness even when all anomalous second moments vanish.}
\label{fig:mirror_pair_phase}
\end{figure}

\section*{Reference-Free Hidden Handedness}

What carries the handedness of the quantum enantiomers? At first sight, the origin of chirality appears to lie in the anomalous moments $M_{14}$ and $M_{23}$, whose relative phase determines the expectation value of the pair-chirality pseudoscalar. However, each of these moments depends on the absolute squeezing phase $\theta$, whereas their relative 
coherence
\begin{align}
    \Gamma_\chi = M_{14} M_{23}^* = n(n+1)e^{i\delta},
\end{align}
is independent of $\theta$. This suggests that the handedness is a relational property of the two mirror-related photon-pair processes, which persists even in the absence of an absolute optical phase reference.
To establish this crucial result, we completely randomize the common squeezing phase $\theta$~\cite{durkin2004resilience}, while preserving the relative phase $\delta$~\cite{bartlett2007reference}, resulting in the phase-averaged state
\begin{align}
\label{eq:twirl}
    \rho(\delta) = \frac{1}{2\pi} \int_0^{2\pi} d\theta \,\dyad{\Psi(\theta,\delta)}.
\end{align}

Remarkably, this operation removes every anomalous second moment of the electromagnetic field, while leaving its handedness exactly unchanged (Appendix). Hence, quantum chirality is not handedness of the anomalous moment matrix $M$, which includes phase-referenced optical coherence, instead the fundamental object is the reference-free coherence between the two quantum optical mirror-processes. This leads to the following theorem.

\emph{Theorem 3. (Reference-free hidden handedness)}
For the canonical family of quantum enantiomers, averaging over the common squeezing phase eliminates the entire anomalous covariance while exactly preserving the coherence between the two mirror-related photon-pair processes,
\begin{align}
    \expval*{\hat a_i\hat a_j}_{\rho(\delta)} = 0 \quad \forall\,i,j, \qquad \expval*{\hat B^\dagger\hat A}_{\rho(\delta)} = n(n+1)e^{i\delta}.
\end{align}
Consequently, the expectation value of the pair-chirality pseudoscalar is invariant under common-phase averaging
\begin{align}
    \expval*{\hat C_\chi}_{\rho(\delta)} = \expval*{\hat C_\chi}_{\ket{\Psi(\theta,\delta)}} = n(n+1) \sin(\delta).
\end{align}

Theorem 3 establishes that the phase-averaged state remains chiral if and only if $\sin(\delta) \neq 0$, even though all information about its handedness has disappeared from the complete covariance matrix. In particular, the two quantum enantiomers $\rho(\delta)$ and $\rho(-\delta)$ possess identical first and second field moments, identical photon-number distributions in the circular polarization basis and exactly zero total photon helicity. Yet, they retain equal and opposite handedness, encoded in the imaginary part of the fourth-order coherence $\Gamma_\chi = \expval*{\hat a_2^\dagger\hat a_3^\dagger \hat a_1\hat a_4}_{\rho(\delta)}$.

The physical origin of this robustness becomes transparent in the photon-number representation. Averaging over the common squeezing phase destroys coherence between sectors of different total photon-pair number, while preserving coherence between the different ways of distributing a fixed number of photon pairs over the two mirror-related pathways. 
The handedness therefore does not require an absolute optical phase reference, it is a property of coherence between two mirror-related quantum pathways.
It is precisely this coherence within each photon-pair sector that carries the hidden handedness. Thus, even when every squeezing angle is erased, the relative phase between the two quantum optical processes survives, rendering chirality accessible without an absolute optical phase reference.

Interestingly, the complete covariance matrix of either phase-averaged quantum enantiomer is identical to that of four independent thermal modes with mean photon occupation $n$. Consequently, any Gaussian state compatible with these first and second moments is achiral. The hidden handedness therefore constitutes a direct manifestation of non-Gaussian correlations in the phase-averaged state~\cite{weedbrook2012gaussian}.

\section*{The quantum chirality witness}

The chiral witness theorem of Eq.~\eqref{eq:witness} is sufficient for hidden chirality in the quantum state $\rho$, and also necessary for the canonical family of bright quantum enantiomers $\ket{\Psi(\theta,\delta)}$ (Theorem 2). Now, in order to exclude classical field states, we provide a witness that certifies chirality and nonclassicality simultaneously, and furthermore survives common-phase averaging. 

The pair-chirality pseudoscalar $\Cx$ introduced before is mirror-odd under transformation, so we introduce the mirror-even observable
\begin{align}
    \hat K = \frac{\hat N_1 \hat N_2 + \hat N_3 \hat N_4}{2},
\end{align}
which measures the photon-number correlations ($\hat N_i = \hat a_i^\dagger \hat a_i$) between opposite polarizations at each frequency. 
For a classical field with non-negative Glauber-Sudarshan $P$-distribution~\cite{glauber1963coherent, sudarshan1963equivalence}, the mirror-even ($\hat K$) and mirror-odd ($\Cx$) observables obey the following bound (see Appendix)
\begin{align}
    | \expval*{\Cx}_{\text{cl}} | \leq \expval*{\hat K}_{\text{cl}}.
\end{align}

Now, we define two Hermitian witnesses $\hat W_\pm = \hat K \mp \Cx$, where a negative expectation value of either witness establishes both properties of nonclassicality and quantum chirality. Every non-negative $P$ field obeys $\expval*{\hat W_\pm} \geq 0$, and every achiral state has $\expval*{\Cx} =0$ such that $\expval*{\hat K}\geq 0$.
Crucially, the two witnesses $\hat W_\pm$ are mirror-reflections of each other $\Pcal \hat W_+ \Pcal^\dagger = \hat W_-$, such that the violated branch identifies the sign of the quantum state handedness. 

Particularly, our existing canonical family of quantum enantiomers violates the nonclassical chirality witness. Given the mean occupatons $\expval*{\hat N_1 \hat N_2} = \expval*{\hat N_3 \hat N_4} = n^2$, since these products involve occupations belonging to the two independent squeezing channels, such that $\expval*{\hat K } = n^2$, and $\expval*{\Cx}$ from Eq.~\eqref{eq:Cvalue}, we have $\expval*{\hat W_\pm} = n^2 \mp n(n+1)\sin(\delta)$. At the two maximally chiral quantum enantiomers $\delta = \pm \pi/2$, we have
\begin{align}
    \expval*{\hat W_+}_{\delta = \pi/2}= - n, \qquad \expval*{\hat W_-}_{\delta = -\pi/2}= - n.
\end{align}

Hence, every nonzero squeezing within the canonical family produces quantum enantiomers that are certified as both chiral and nonclassical. Crucially, both $\expval*{\hat K}$ and $\expval*{\Cx}$ survive the twirling over the squeezing phase From Eq.~\eqref{eq:twirl}, such that $\expval*{\hat W_\pm}$ also certifies the phase-averaged states $\rho(\delta)$, even though all anomalous second moments vanish identically. 
To combine these insights, we introduce the signed quantum chirality certificate
\begin{align}
\label{eq:signed_Q}
    \mathcal{Q}_\chi (\rho) = \operatorname{sgn}\left(\expval*{\Cx}_\rho \right) \left[ |\expval*{\Cx}_\rho| - \expval*{\hat K}_\rho \right]_+,
\end{align}
where $[x]_+ = \max (x,0)$ and $\operatorname{sgn}(x)$ denotes the sign function with $\operatorname{sgn}(0)=0$. This allows to state the final key theorem of this work by providing a condition for the state $\rho$ to be simultaneously chiral and nonclassical (proof in Appendix).\\

\emph{Theorem 4. (Quantum chirality witness)}
Let $\mathcal{C}$ and $\mathcal{A}$ denote the sets of classical and achiral optical states, respectively. For any quantum state $\rho$ with finite fourth-order moments, the signed quantum chirality certificate of Eq.~\eqref{eq:signed_Q} provides a sufficient condition for quantum chirality,
\begin{align}
    \mathcal{Q}_\chi(\rho) \neq 0 \quad\Longrightarrow \quad \rho\notin\operatorname{conv} (\mathcal{C}\cup\mathcal{A}).
\end{align}

Thus, $Q_\chi$ constitutes a pseudoscalar functional of the quantum state that simultaneously certifies handedness and nonclassicality, independently of the proper alignment of the optical field.
While the magnitude of $Q_\chi(\rho)$ quantifies the violation of the classical bound, its sign identifies the handedness of the quantum state.
The signed quantum chirality is zero for every classical field and for all achiral states. It furthermore reverses sign under mirror reflection $\mathcal{Q}_\chi(\rho) = - \mathcal{Q}_\chi(\Pcal \rho \Pcal^\dagger)$, and since both $\hat C_\chi$ and $\hat K$ are invariant under proper transformations, with $\hat C_\chi$ being mirror-odd and $\hat K$ mirror-even, the signed quantum chirality witness satisfies
\begin{align}
    Q_\chi(U_g\rho U_g^\dagger) &= Q_\chi(\rho), \qquad \forall\, g\in G_+.
\end{align}

For the canonical family of quantum enantiomers, we obtain that the states are nonclassical and chiral if and only if
\begin{align}
    \mathcal{Q}_\chi(\rho(\delta)) \neq 0 \iff \abs{\sin(\delta)} > \frac{n}{n+1},
\end{align}
for $n>0$, and attains $\mathcal{Q}_\chi=\pm n$ at $\delta=\pm\pi/2$, respectively, independently of the absolute squeezing phase and even after its complete randomization.\\

This result identifies chiral optical coherence whose magnitude exceeds a bound obeyed by every classical stochastic field, and the witness jointly certifying handedness and nonclassicality.
Furthermore, and an even stronger statement, a non-zero certificate excludes mixtures of classical chiral light and achiral nonclassical light.

\section*{Outlook}

We have uncovered a new form of quantum light that encodes chiral symmetry structures exclusively in the correlations of the field fluctuations. Particularly, the introduced family of quantum enantiomers possess mirror-odd relational coherence, which survives phase averaging, and is certification beyond classical–achiral mixtures.
These results establish that quantum light can possess hidden handedness even in the complete absence of photon helicity or chiral field trajectories, with each frequency individually remaining unpolarized to all orders~\cite{prakash1971density}. 
Furthermore, both states reside entirely in the zero-helicity sector, $\hat{\Lambda}\ket{\Psi(\theta,\delta)}=0$, and exhibit vanishing mean conventional optical chirality~\cite{tang2010optical, bliokh2011characterizing, coles2012chirality}. Yet, their pair-chirality pseudoscalars have opposite signs, revealing a form of optical handedness encoded exclusively in the relational coherence between mirror-related quantum optical processes.

A nonzero witness $\mathcal{Q}_\chi$ provides a sufficient but not necessary condition for quantum chirality. As established in Theorem 4, it excludes any statistical mixture in which handedness is supplied by classical fields and nonclassicality by achiral fields. 
An important consequence is that the quantum chirality witness does not detect all possible states that are nonclassical and chiral. A witness for the entire state space needs to certify both properties simultaneously. 
However, hidden chirality can also reside in higher-order field coherences that escape detection by the fourth-order pair-chirality pseudoscalar. This suggests a hierarchy of hidden quantum chirality, in which handedness emerges at successively higher orders of optical coherence, analogous to established hierarchies of optical nonclassicality~\cite{richter2002nonclassicality, shchukin2005nonclassical} or optical polarization~\cite{de2013multipolar}.

\section*{Appendix}

\subsection*{Transformation invariance of the chiral witness operator}

For the optical mode of frequency $j \in \{ \omega, 2 \omega\}$, and polarization $\lambda \in \{ +1,-1\}$, propagating along $z$, an axial rotation with angle $\varphi$ acts as
\begin{equation}
    U_z^\dagger(\varphi)\hat a_{j,\lambda}U_z(\varphi) = e^{-i\lambda\varphi} \hat a_{j,\lambda}.
\end{equation}

Hence $\hat A = \hat a_{\omega,+} \hat a_{2\omega,-}$ and $\hat B = \hat a_{\omega,-} \hat a_{2\omega,+}$ are invariant, and a time translation by $\tau$ gives
\begin{equation}
    \hat A \mapsto e^{-i3 \omega \tau}\hat A, \qquad \hat B \mapsto e^{-i3\omega\tau}\hat B,
\end{equation}
whereas a longitudinal translation produces the analogous common phase $e^{i(k_\omega+k_{2\omega})z_0}$. Therefore, the pair-coherence operator $\hat A \hat B^\dagger$ and $\hat C_\chi$ are invariant. Any proper spatial rotation that maps the one-direction support $+\bm e_z$ back onto itself belongs to $SO(2)_z$, and rotations that send $+\bm e_z$ elsewhere cannot superimpose the transformed state with the original state.

\subsection*{Proof of Theorem 1: Hidden chirality witness}

Let $G_+$ act unitarily on the optical Hilbert space and let $\Pcal$ be an improper transformation that normalizes the proper group, $\Pcal U_g\Pcal^\dagger=U_{g'}$ with $g'\in G_+$. The state is achiral when the mirror state $\Pcal\rho\Pcal^\dagger$ lies on the same proper orbit as $\rho$, that is, when $\rho=U_g\Pcal\rho\Pcal^\dagger U_g^\dagger$ for some $g\in G_+$. This is the state-space formulation underlying the operational definition in the main text. If a Hermitian operator $\hat X_\chi$ obeys Eq.~\eqref{eq:sym} and the field is achiral, then
\begin{align}
    \Tr(\rho \hat X_\chi) =\Tr(U_g \Pcal \rho \Pcal^\dagger U_g^\dagger \hat X_\chi) =\Tr(\rho\Pcal^\dagger U_g^\dagger \hat X_\chi U_g\Pcal) =-\Tr(\rho \hat X_\chi),
\end{align}
which proves the hidden chirality witness theorem for Hermitian operator $\Cx$.

\subsection*{Proof of Theorem 2: Necessary and sufficient condition for the canonical family}

Consider the canonical family of states $\ket{\Psi(\theta,\delta)}$ with nonzero squeezing strength $r>0$ and mean photon occupation $n=\sinh^2 r$. We prove that the state is chiral if and only if $\sin(\delta) \neq 0$.

\emph{Sufficiency.}
The expectation value of the pair-chirality pseudoscalar is given by $\expval*{\Cx} = n(n+1) \sin(\delta)$. For any nonzero squeezing strength, $\sin(\delta) \neq 0$ implies $\expval*{\Cx} \neq 0$, which establishes chirality by Theorem 1.

\emph{Necessity.}
We prove the converse by showing that whenever $\sin (\delta) = 0$, the state is superimposable on its mirror image. Since mirror reflection exchanges the two pair-creation processes and leaves the vacuum invariant, we have
\begin{align}
    \mathcal{P} \ket{\Psi(\theta,\delta)} = \hat S_A(re^{i\theta_B}) \hat S_B(re^{i\theta_A})\ket{0} = \ket{\Psi(\theta,-\delta)}.
\end{align}

For $\delta=0\pmod{2\pi}$, the two squeezing phases coincide modulo $2\pi$, and the state is therefore mirror invariant $\Pcal\ket{\Psi(\theta,\delta)}= \ket{\Psi(\theta,\delta)}$.
For $\delta = \pi\pmod{2\pi}$, exchanging the two squeezing phases is equivalent to shifting their common phase by $\pi$, such that $\Pcal\ket{\Psi(\theta,\delta)} = \ket{\Psi(\theta+\pi,\delta)}$.
Since both pair-creation processes carry the same energy $3\hbar\omega$, a temporal translation $U_t(\tau)$ acts as $U_t(\tau)\ket{\Psi(\theta,\delta)} = \ket{\Psi(\theta-3\omega\tau,\delta)}$. Choosing $\tau=\pi/(3\omega)$ therefore yields $U_t (\pi/(3\omega)) \Pcal\ket{\Psi(\theta,\delta)} = \ket{\Psi(\theta,\delta)}$.
Hence, in both cases the mirror state can be superimposed on the original state by an allowed proper transformation, proving achirality. Together these implications prove Theorem 2. 

Since the mean field vanishes and the one-photon coherence matrix satisfies $N_{ij}=n\delta_{ij}$ independently of $\delta$, the chirality of the canonical family is necessarily hidden from first-order optical observables.

\subsection*{Proof of Theorem 3: Reference-free hidden handedness}

To establish the reference-free character of the hidden handedness, we consider the uniform average over the common squeezing phase from Eq.~\eqref{eq:twirl}.
Since the anomalous moments of the canonical family depend explicitly on the common squeezing phase according to
\begin{align}
    M_{14}(\theta,\delta) = -\sqrt{n(n+1)}e^{i(\theta+\delta/2)}, \quad M_{23}(\theta,\delta) = -\sqrt{n(n+1)}e^{i(\theta-\delta/2)},
\end{align}
averaging over $\theta$ eliminates both moments. Consequently, the entire anomalous covariance matrix vanishes,
\begin{align}
    \expval*{\hat a_i\hat a_j}_{\rho(\delta)} = \frac{1}{2\pi}\int_0^{2\pi}d\theta \, M_{ij}(\theta,\delta) = 0, \quad \forall\,i,j.
\end{align}

The mean field and the one-photon coherence matrix remain unchanged, such that
\begin{align}
    \expval*{\hat a_i}_{\rho(\delta)} &= 0,\quad \expval*{\hat a_i^\dagger\hat a_j}_{\rho(\delta)} = n\delta_{ij}.
\end{align}

Hence, the complete covariance matrix of the phase-averaged state is independent of the relative phase $\delta$ and coincides with that of four independent thermal modes of 
mean photon occupation $n$.
In contrast, the fourth-order coherence between the two mirror-related pair processes satisfies
\begin{align}
    \Gamma_\chi = \operatorname{Tr} [\rho(\delta)\hat B^\dagger\hat A] = \frac{1}{2\pi}\int_0^{2\pi}d\theta\, M_{23}^*(\theta,\delta)M_{14}(\theta,\delta) = n(n+1)e^{i\delta}.
\end{align}

Here, the factorization of the fourth-order coherence into  anomalous second moments is performed for each fixed squeezing phase prior to averaging. The common phase cancels identically in their product, yielding
\begin{align}
    \expval*{\Cx}_{\rho(\delta)}  = \operatorname{Im}(\Gamma_\chi) = n(n+1)\sin(\delta).
\end{align}
Thus, averaging over the common squeezing phase preserves the expectation value of the pair-chirality pseudoscalar exactly, while eliminating all anomalous second moments.

The physical origin of the surviving coherence becomes apparent in the Fock basis representation. Introducing $q=\tanh^2r$, and denoting by $m$ the total number of photon pairs distributed over the two squeezing processes, the canonical state can be written as
\begin{align}
    \ket{\Psi(\theta,\delta)} = (1-q)\sum_{m=0}^{\infty} (-\sqrt{q})^m e^{im\theta} \sum_{k=0}^{m} e^{i(k-m/2)\delta} \ket{k,m-k,m-k,k}.
\end{align}
Averaging over the common squeezing phase eliminates coherences between sectors of different total photon-pair number according to $\int_0^{2\pi} d\theta \exp[i(m-m')\theta] = 2\pi \delta_{mm'}$.
The resulting density operator therefore assumes the block-diagonal form~\cite{durkin2004resilience}
\begin{align}
    \rho(\delta) = \sum_{m=0}^{\infty}p_m \dyad{\psi_m(\delta)},
\end{align}
where $p_m = (m+1)(1-q)^2q^m$, and 
\begin{align}
    \ket{\psi_m(\delta)} = \frac{1}{\sqrt{m+1}} \sum_{k=0}^{m}e^{ik\delta} \ket{k,m-k,m-k,k}.
\end{align}

Within each sector of fixed photon-pair number, the relative phase $\delta$ remains fully preserved in the coherences between different pair allocations.
To explicitly evaluate their contribution to the handedness, we introduce the notation $\ket{k;m} \equiv \ket{k,m-k,m-k,k}$. The pair-coherence operator transfers a photon pair from one squeezing channel to the other while preserving the total photon-pair number,
\begin{align}
    \hat B^\dagger\hat A\ket{k;m} = k(m-k+1)\ket{k-1;m},
\end{align}
for $k\geq1$, and annihilates the state for $k=0$. Consequently,
\begin{align}
    \bra{\psi_m(\delta)} \hat B^\dagger\hat A \ket{\psi_m(\delta)} = \frac{e^{i\delta}}{m+1} \sum_{k=1}^{m}k(m-k+1) = \frac{m(m+2)}{6}e^{i\delta}.
\end{align}

The contribution of each fixed photon-pair sector to the hidden handedness is therefore given by
\begin{align}
    \bra{\psi_m(\delta)}\Cx \ket{\psi_m(\delta)} = \frac{m(m+2)}{6}\sin\delta.
\end{align}
Summing over all sectors recovers
\begin{align}
    \expval*{\Cx}_{\rho(\delta)} = \sum_{m=0}^{\infty}p_m \frac{m(m+2)}{6}\sin\delta = n(n+1)\sin\delta.
\end{align}
This establishes that the hidden handedness originates entirely from coherences within sectors of fixed total photon-pair number and is therefore independent of an absolute optical phase reference.

\subsection*{Proof of Theorem 4: Quantum chirality certificate}

\emph{Classical bound.}
A classical optical state admits a non-negative Glauber--Sudarshan $P$-distribution~\cite{glauber1963coherent,sudarshan1963equivalence},
\begin{equation}
    \rho = \int d^{8}\alpha\, P(\bm{\alpha}) \dyad{\bm{\alpha}}, \qquad P(\bm{\alpha}) \geq 0.
\end{equation}

For any product of coherent states, writing $I_j = |\alpha_j|^2$, the expectation value of the pair-chirality pseudoscalar satisfies~\cite{miranowicz2010testing}
\begin{align}
    |\expval*{\Cx}_{\bm{\alpha}}| = |\operatorname{Im} (\alpha_1\alpha_4\alpha_2^*\alpha_3^*)| \leq \sqrt{I_1I_2I_3I_4} \leq \frac{I_1I_2+I_3I_4}{2} = \expval*{\hat K}_{\bm{\alpha}},
\end{align}
where the last inequality follows from the arithmetic--geometric mean inequality. Using the triangle inequality and averaging over any non-negative $P$-distribution yields
\begin{align}
    |\expval*{\Cx}_{\mathrm{cl}}| \leq \int d^{2m}\alpha\,P(\bm{\alpha}) |\expval*{\Cx}_{\bm{\alpha}}| \leq \expval*{\hat K}_{\mathrm{cl}}.
\end{align}

This bound applies to arbitrary classical mixtures, including classical fields with fluctuating intensities and hidden phase correlations, and follows the normally ordered moment approach to optical nonclassicality~\cite{shchukin2005nonclassical}.

\emph{Achiral bound.}
For any achiral state $\rho_{\mathrm{ach}}$, Theorem 1 implies that $\expval*{\Cx}_{\mathrm{ach}}=0$. Since $\hat K$ is positive semidefinite, it follows immediately that
\begin{align}
    |\expval*{\Cx}_{\mathrm{ach}}| = 0 \leq \expval*{\hat K}_{\mathrm{ach}}.
\end{align}

Hence, the same inequality holds for every achiral state, irrespective of its nonclassicality.

\emph{Convexity and certification of quantum chirality.}
Let $\mathcal{C}$ and $\mathcal{A}$ denote the sets of classical and achiral optical states, respectively. Introducing the two Hermitian witness operators
\begin{align}
    \hat W_\pm = \hat K \mp \Cx,
\end{align}
the preceding bounds establish that
\begin{align}
    \expval*{\hat W_\pm}_\rho \geq 0 \qquad \forall\,\rho\in\mathcal{C}\cup\mathcal{A}.
\end{align}

By linearity of the expectation value, this inequality extends to the entire convex hull. Indeed, for any state $\rho=\sum_j p_j \rho_j$, with $p_j \geq 0$, $\sum_j p_j=1$ and $\rho_j \in \mathcal{C}\cup\mathcal{A}$, we obtain
\begin{align}
    \expval*{\hat W_\pm}_\rho = \sum_j p_j\expval*{\hat W_\pm}_{\rho_j} \geq 0.
\end{align}

Since
\begin{align}
    \min_{\pm}\expval*{\hat W_\pm}_\rho = \expval*{\hat K}_\rho - |\expval*{\Cx}_\rho|,
\end{align}
a negative expectation value of either witness is equivalent to a nonzero signed quantum chirality certificate,
\begin{align}
    \mathcal{Q}_\chi(\rho) = \operatorname{sgn}\!\left(\expval*{\Cx}_\rho\right) \left[ |\expval*{\Cx}_\rho|-\expval*{\hat K}_\rho \right]_+.
\end{align}

Consequently,
\begin{align}
    \mathcal{Q}_\chi(\rho)\neq0 \quad \Longrightarrow \quad \rho \notin \operatorname{conv} (\mathcal{C}\cup\mathcal{A}),
\end{align}
which establishes that the state is simultaneously chiral and nonclassical. Moreover, its handedness cannot be explained by a statistical mixture in which chirality is supplied by classical fields and nonclassicality by achiral fields.

\emph{Transformation properties.}
Since each photon-number operator $\hat N_i$ is invariant under the proper transformations $U_g$, and mirror reflection exchanges $\hat N_1\leftrightarrow\hat N_2$ and $\hat N_3\leftrightarrow\hat N_4$, we have
\begin{align}
    U_g^\dagger\hat K U_g = \hat K, \qquad \Pcal^\dagger\hat K \Pcal = \hat K.
\end{align}

Together with the transformation properties of the pair-chirality pseudoscalar, this implies
\begin{align}
    U_g^\dagger\hat W_\pm U_g = \hat W_\pm, \qquad \Pcal^\dagger \hat W_\pm \Pcal = \hat W_\mp.
\end{align}

Accordingly, the signed quantum chirality certificate satisfies
\begin{align}
    \mathcal{Q}_\chi(U_g\rho U_g^\dagger) &= \mathcal{Q}_\chi(\rho) \quad \forall\,g\in G_+, \qquad \mathcal{Q}_\chi( \Pcal \rho \Pcal^\dagger) = -\mathcal{Q}_\chi(\rho).
\end{align}

Thus, $\mathcal{Q}_\chi$ is a pseudoscalar functional of the  quantum state whose magnitude quantifies the violation of the classical bound and whose sign identifies the handedness of the certified state. This completes the proof.

\subsubsection*{Acknowledgements}
I gratefully acknowledge stimulating discussions with Isaac Tesfaye on chiral symmetries. 
ICFO-QOT group acknowledges support from:MCIN/AEI (PGC2018-0910.13039/501100011033,  CEX2019-000910-S/10.13039/501100011033, Plan National STAMEENA PID2022-139099NB, I00, project funded by MCIN/AEI/10.13039/501100011033 and by the ``European Union NextGenerationEU/PRTR'' (PRTR-C17.I1), FPI); Fundació Cellex; Fundació Mir-Puig; Generalitat de Catalunya (European Social Fund FEDER and CERCA program;Barcelona Supercomputing Center MareNostrum (FI-2023-3-0024); EU funding  (EU Horizon 2020 FET-OPEN QU-ATTO, 101168628, HORIZON-CL4-2022-QUANTUM-02-SGA  PASQuanS2.1.

\bibliographystyle{unsrt}
\bibliography{literatur.bib}

\end{document}